\documentclass[10pt,conference]{IEEEtran}
\IEEEoverridecommandlockouts
\usepackage[numbers,sort&compress]{natbib}
\usepackage{amsmath,amssymb,amsfonts}
\usepackage{algorithmic}
\usepackage{graphicx}
\usepackage{textcomp}
\usepackage{url}
\usepackage{xspace}
\usepackage{booktabs} 
\usepackage{caption}
\usepackage[hidelinks]{hyperref}
\def\BibTeX{{\rm B\kern-.05em{\sc i\kern-.025em b}\kern-.08em
    T\kern-.1667em\lower.7ex\hbox{E}\kern-.125emX}}

\usepackage{framed}
\newcounter{rqs}[section]

\usepackage[table]{xcolor}

\definecolor{nordRed}{RGB}{191,97,106}
\definecolor{nordOrange}{RGB}{208,135,112}
\definecolor{nordYellow}{RGB}{235,203,139}
\definecolor{nordGreen2}{RGB}{152, 187, 186} 
\definecolor{nordGreen}{RGB}{163, 190, 140}
\definecolor{nordPurple}{RGB}{180, 142, 173}
\definecolor{darkred}{RGB}{139,0,0}
\definecolor{bytedanceGreen}{RGB}{97,212,186}
\definecolor{bytedanceBlue}{RGB}{68,111,247}
\definecolor{bytedanceDarkBlue}{RGB}{34,63,152}
\definecolor{graybg}{RGB}{242,244,247}

\newcommand{\agentbox}{\textnormal{\textsc{AgentBox}}\xspace}
\newcommand{\tiktok}{\textnormal{{TikTok}}\xspace}

\usepackage{fontawesome}
\usepackage{tcolorbox}
\usepackage{multirow} 

\tcbuselibrary{breakable}

\definecolor{findingbg}{RGB}{218,244,237}
\newcounter{findingcounter}
\newtcolorbox{findingBox}{
  colback=findingbg, 
  colframe=findingbg, 
  left=0mm, 
  right=0mm, 
  top=0mm, 
  bottom=0mm, 
  boxsep=0mm, 
  arc=0mm, 
  outer arc=0mm, 
  breakable=true,
  before upper={
  \stepcounter{findingcounter}
  \textbf{\faSearch~Finding~\thefindingcounter: }}
}

\definecolor{takeawaybg}{RGB}{225,232,253}
\newcounter{takeawaycounter}
\newtcolorbox{takeawayBox}{
  colback=takeawaybg, 
  colframe=takeawaybg, 
  left=0mm, 
  right=0mm, 
  top=0mm, 
  bottom=0mm, 
  boxsep=0mm, 
  arc=0mm, 
  outer arc=0mm, 
  breakable=true,
  before upper={
  \stepcounter{takeawaycounter}
  \textbf{\faCheckSquareO~Takeaway~\thetakeawaycounter: }}
}

\begin{document}

\title{From Heterogeneous Agents to Production Workflows: Designing and Deploying \agentbox
\\
}

\makeatletter
\newcommand{\linebreakand}{%
  \end{@IEEEauthorhalign}
  \hfill\mbox{}\par
  \mbox{}\hfill\begin{@IEEEauthorhalign}
}
\makeatother
\author{\IEEEauthorblockN{Yirui He\IEEEauthorrefmark{1}\thanks{\IEEEauthorrefmark{1}This work was conducted during the first author's internship at TikTok Inc.}}
\IEEEauthorblockA{\textit{University of California, Irvine} \\
yiruih@uci.edu}
\and
\IEEEauthorblockN{Xiaoxu Liu}
\IEEEauthorblockA{\textit{TikTok Inc.} \\
liuxiaoxu.1024@bytedance.com}
\and
\IEEEauthorblockN{Ruitao Yin}
\IEEEauthorblockA{\textit{TikTok Inc.} \\
yinruitao.org@bytedance.com}
\and \linebreakand
\IEEEauthorblockN{Xian Shu}
\IEEEauthorblockA{\textit{TikTok Inc.} \\
shuxian@bytedance.com}
\and
\IEEEauthorblockN{Hongquan Lai}
\IEEEauthorblockA{\textit{TikTok Inc.} \\
laihongquan@bytedance.com}
\and
\IEEEauthorblockN{Haoyun Xu}
\IEEEauthorblockA{\textit{TikTok Inc.} \\
haoyun.xu@bytedance.com}
}
\maketitle

\begin{abstract}
As AI agents increasingly automate complex software engineering tasks, independently configured agents create fragmented development environments. Integrating these heterogeneous agents into unified delivery workflows requires shared infrastructure for interoperability, capability reuse, and coordination across stages. We present \agentbox, a production platform deployed at TikTok that standardizes agent interfaces. It enables capability reuse and stateful delegation via an Agent Hub and Agent-to-Agent (A2A) communication, facilitating delivery across multiple stages while preserving execution context, permission boundaries, and human control. Over 12 weeks, weekly active users increased from 430 to 1,336. Of the 382 Hub downloads with identifiable uploaders and downloaders, 64.14\% involved different accounts. Live production requirement records showed that human interventions primarily unblocked execution and allowed paused workflows to resume from their preserved state. Although organizational dashboards indicated reduced delivery times and increased throughput, individual requirement records exhibited mixed changes in engineering effort. Our industrial experience underscores the necessity of standardized interoperability, context preservation across handoffs, and explicit transitions for human intervention.
\end{abstract}

\begin{IEEEkeywords}
Agentic Software Engineering, Agent Interoperability, Workflow Orchestration, Human-in-the-loop Systems
\end{IEEEkeywords}

\section{Introduction}
\label{sec:intro}

Large language models (LLMs) have expanded software engineering support beyond code generation~\cite{chen2021evaluating} to repository analysis~\cite{zhang2024autocoderover}, tool integration~\cite{yang2024sweagent}, and environment preparation~\cite{bouzenia2025younameit}. Emerging agent systems address repository-level issue resolution~\cite{jimenez2024swebench,tian2026agent,xiang2026evaluating}, autonomous repair~\cite{bouzenia2025repairagentanautonomous}, specification inference~\cite{ruan2025specrovercodeintent}, execution-guided debugging~\cite{huang2026tracecoderatrace,xiang2026empoweringautonomousdebugging}, and automated testing~\cite{xu2026hallucinationtoconsensus,yu2026scenarioguidedllm}. To orchestrate these tasks, multi-agent frameworks coordinate analysis, coding, and validation via role specialization and collaboration graphs~\cite{hong2024metagpt,qian2024chatdev,dong2024selfcollaborationcode,lin2025soen101code,zhao2026mactgmultiagent}. By synthesizing diverse activities and preserving context across continuous execution stages~\cite{applis2026unified,chen2026tracedev,liu2026evodev}, these advancements reflect a broader shift toward performing substantial portions of software engineering work with agents~\cite{liu2025large,apostolou2026assistance}.

Although industrial studies report successful agent deployments in specific tasks (e.g., requirements-driven verification~\cite{baker2026industrialdeploymentof}, code review~\cite{tantithamthavorn2026rovodevcodereviewer}, software repair with CI-operated evaluation~\cite{bahrami2026kozuchiagenta}, and incident diagnosis~\cite{mao2026stepflyagentictroubleshooting,yao2026anagenticframework}), these studies primarily examine particular engineering stages. Several emerging frameworks attempt to connect these isolated tasks through general execution and dynamic orchestration~\cite{wang2025openhandsanopen, ruan2026aorchestraautomatingsub}. However, scaling these primarily experimental platforms to an enterprise production environment exposes a structural gap. Software delivery inherently depends on coordination across technical and team boundaries~\cite{cataldo2006identification,herbsleb2007global}, and recent empirical studies on framework defects~\cite{zhang2026understandingbugsin} and protocol security~\cite{li2026a2asecbenchaprotocol} highlight strict reliability requirements for such deployments. 
Consequently, scaling these capabilities requires a focus on the organizational integration of independently maintained agents into shared delivery workflows, where heterogeneous execution environments, ownership boundaries, and cross-stage context must be actively coordinated.

At TikTok, software delivery commonly spans multiple engineering teams and technical environments. Intermediate artifacts, decisions, and execution context must therefore traverse functional boundaries and technical domains. Concurrently, engineers independently adopt and configure agents to suit local tasks, environments, and preferences. These isolated choices yield a heterogeneous landscape of capabilities, runtime assumptions, state-management mechanisms, and permission models.
This intersection of cross-functional delivery and decentralized agent adoption creates an integration challenge. Building upon foundational agent capabilities, we address the organizational integration of independently developed agents into a shared software-delivery process. In this industrial setting, capabilities must be reusable across heterogeneous runtimes and ownership boundaries, while workflow context, execution state, and control must be preserved across delivery stages, system failures, and human interventions.

To address this integration problem, we developed \agentbox, a production platform for cross-role agent reuse and coordinated software delivery. \agentbox provides three core mechanisms: \emph{Agent Standardization} presents heterogeneous backends through a common agent and runtime interface; the \emph{Agent Hub} enables capabilities to be discovered and reused while separating distributable artifacts from provider-controlled runtime resources; and \emph{Agent-to-Agent (A2A)} communication provides a uniform abstraction for stateful delegation across local and remote agents. Building on these mechanisms, the \emph{Orchestration Layer} coordinates long-running delivery workflows through persistent task state, recovery mechanisms, and human approval.
We deployed \agentbox within TikTok's production software delivery workflows to evaluate the platform in an industrial setting, intentionally designing it to augment existing processes rather than disrupt established team ownership.

This paper makes the following primary contributions:
\begin{itemize}
\item We identify the integration challenges that arise when independently developed agents participate in workflows spanning cross-functional roles and technical domains. This characterization is grounded in the heterogeneous ecosystem and organizational boundaries at TikTok.
\item We present \agentbox, a production platform that standardizes heterogeneous agents, enables capability reuse and stateful delegation, and orchestrates execution. It maintains persistent requirement context across delivery stages to ensure coordinated, recoverable workflows. 
\item We analyze a sustained production deployment demonstrating substantial growth in voluntary adoption. Telemetry and live requirement tracking reveal active agent distribution, delegated execution, and successful human interventions enabling workflow recovery. Furthermore, organizational metrics indicate improvements in overall delivery time and engineer throughput.
\item We plan to make \agentbox publicly available to facilitate future research in industrial settings and are currently navigating the required corporate approval process.
\end{itemize}

The remainder of the paper is organized as follows. Section~\ref{sec:industrial-context} presents the industrial context at TikTok. Section~\ref{sec:agentbox} describes the design of \agentbox, and Section~\ref{sec:production-instantiation} describes how these mechanisms are instantiated in a multi-team product-delivery workflow. Section~\ref{sec:evaluation} examines this production deployment and presents the results. Section~\ref{sec:discussion} presents implications and threats to validity, Section~\ref{sec:related-work} reviews related work, and Section~\ref{sec:conclusion} concludes the paper.

\section{Industrial Context}
\label{sec:industrial-context}

\subsection{Heterogeneous Agent Ecosystems}
\label{sec:structural-heterogeneity}
As shown in Figure 1, at \tiktok a single product requirement may require coordinated changes across server, web, and mobile repositories and involve PM, RD, and QA, with each team following its own development, review, and release processes. Consequently, engineers participating in the same end-to-end delivery process may work under substantially different technical and operational constraints.
\begin{figure}[hbt]
    \centering
    \includegraphics[width=\linewidth]{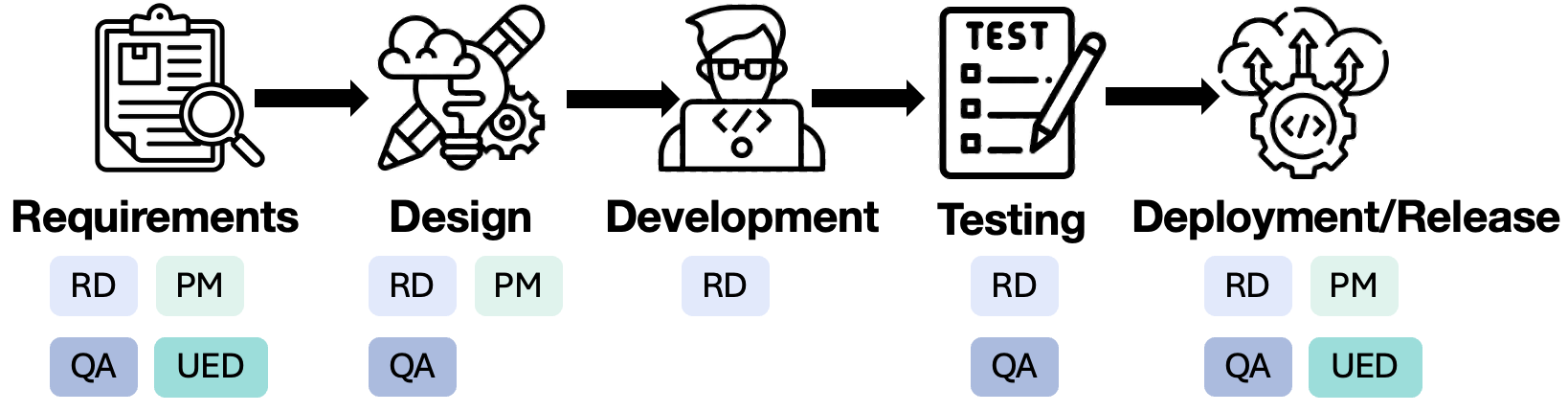}
    \caption{Overview of the software delivery process at TikTok.}
    \label{fig:delivery-process}
    \vspace{-1ex}
    \caption*{\footnotesize \textbf{PM}: Product Manager; \textbf{UED}: User Experience Designer; \textbf{RD}: Research and Development Engineer; \textbf{QA}: Quality Assurance Engineer.}
    \vspace{-2ex}
\end{figure}

These differences also shape agent adoption. Distinct engineering tasks require different workflows and development environments. To support these specific workflows, engineers independently develop and configure task-specific agents. When building these agents, they adopt diverse underlying tools, such as Claude Code~\cite{claudeClaudeCode}, Codex~\cite{codex}, and Cursor~\cite{cursorCodingAgent}, based on their varying interaction models, permission controls, and personal preferences. Thus, agents developed by engineers in different roles rely on disparate backends and execution conventions, complicating their invocation and observation without additional integration.

Addressing this need for integration without restricting backend diversity directly shaped the design of \agentbox. To support an evolving ecosystem of tools, this industrial context requires a common interface for agent identity, context, capabilities, invocation, and execution. Such an architectural abstraction actively decouples the heterogeneous backend logic from central orchestration services. Consequently, engineers in different roles can integrate their preferred models and execution tools into a shared, end-to-end delivery workflow.

\subsection{The Coordination Gap}
\label{sec:collaboration-bottleneck}
At TikTok, software delivery is a collaborative process that progresses across design, development, testing, and deployment, as illustrated in \autoref{fig:delivery-process}. Artifacts and decisions produced at one stage serve as necessary inputs for subsequent stages. To support this end-to-end workflow, the application of AI agents must extend beyond isolated tasks and cross traditional organizational boundaries.

Independently developed agents usually function effectively within their native execution environments. Integrating them into cross-stage workflows exposes infrastructure gaps~\cite{google2025a2a}. Without stable identities and standardized descriptions, initial agent discovery and invocation prove difficult. Once invoked, agents operate with fragmented context, rendering upstream design decisions and test results inaccessible to downstream stages. This fragmentation extends to execution control, as no uniform, stateful mechanism exists for delegating tasks and receiving results. Beyond these interaction challenges, distributing capabilities across organizational boundaries introduces inherent permission risks: Copying configurations reproduces only partial capabilities, while exposing original runtimes risks disclosing private knowledge and credentials~\cite{wang2025large}.

Consequently, overcoming these infrastructure gaps to support shared delivery workflows demands robust architectural mechanisms for agent discovery, continuous context sharing, stateful delegation, and capability reuse under explicit permission boundaries.

\subsection{Reliable Agent Workflows in Production}
\label{sec:production-constraints}
Beyond foundational integration mechanisms, robust end-to-end delivery workflow automation encompasses long-running executions, which are susceptible to failures, timeouts, and delays. To maintain execution integrity, preserving intermediate states enables tasks to resume from the point of interruption, preventing premature termination or full restarts. Furthermore, artifacts produced within these workflows are subject to evaluations (e.g., functional testing and system validation). Failed evaluations should trigger a formalized feedback mechanism, routing the context back to the responsible upstream agent to enable a cycle of iterative refinement.

As workflow complexity scales, a single agent often lacks the comprehensive capabilities required for end-to-end execution. Addressing this limitation requires hierarchical task delegation, enabling agents to dynamically form deep dependency graphs. However, without formal execution limits, this recursive delegation may create cyclic dependencies or unbounded resource consumption. 

Moreover, critical operations also expose the inherent limits of full autonomy. Such scenarios should incorporate human-in-the-loop interventions, suspending execution to surface the context for explicit approval. The workflow can subsequently proceed or terminate based on this input, preserving decision provenance to ensure traceability.
Addressing these operational requirements demands persistent state, bounded delegation, and explicit approval points across the workflow.
\section{\agentbox}
\label{sec:agentbox}

\agentbox enables heterogeneous, independently developed agents to participate in shared software-delivery workflows while allowing agent owners to retain their preferred models, tools, and execution environments. As illustrated in \autoref{fig:agentbox}, \agentbox provides three core platform mechanisms and an \textit{Orchestration Layer}. \textit{Agent Standardization} exposes heterogeneous agents through a common interface; the \textit{Agent Hub} enables agent capabilities to be discovered and reused by other users; \textit{Agent-to-Agent (A2A)} communication supports stateful delegation among agents; and the \textit{Orchestration Layer} coordinates execution across delivery stages.

Agents read and update a \textit{Persistent Requirement Context} that carries requirement-level artifacts and execution state across stages, including design documents, code and pull requests, test results, and deployment records. 

\begin{figure}[hbt]
    \centering
    \includegraphics[width=0.7\linewidth]{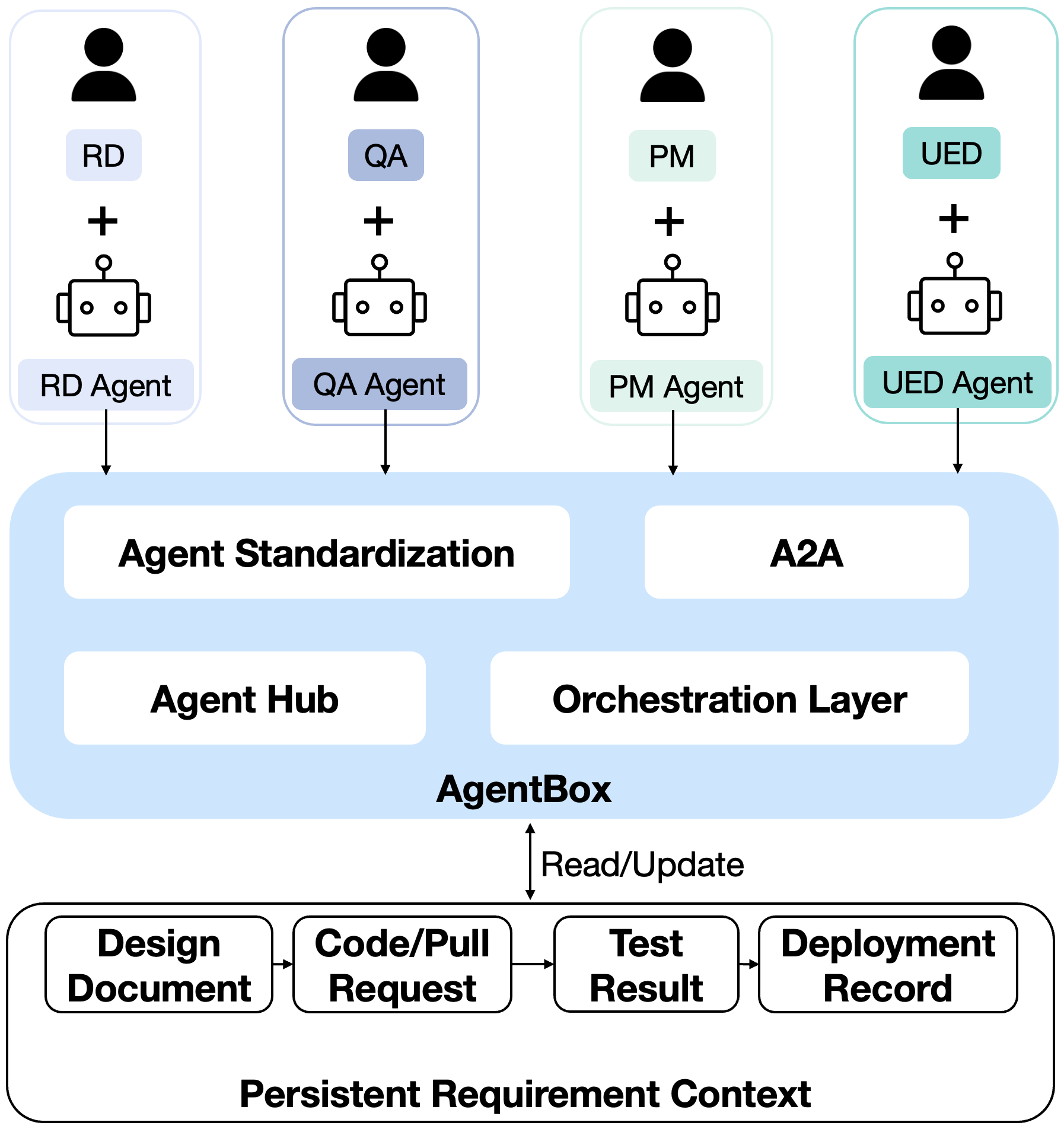}
    \caption{Architecture of \agentbox}
    \label{fig:agentbox}
    \vspace{-3ex}
\end{figure}

\subsection{Agent Standardization}
\label{sec:agent-standardization}
At TikTok, agent backends differ in the models they use and in how they represent agent identity, configure execution, maintain conversational state, expose runtime capabilities, and report execution events. Integrating each backend with platform services would expose those services to backend-specific assumptions, increasing coupling and the scope of changes required to support additional backends~\cite{Parnas1972Criteria,Garlan1995Architectural}. To limit such coupling, \agentbox standardizes how heterogeneous agent backends are represented and accessed by platform services.
This standardization is realized through a \textit{standardized agent resource model} and a \textit{runtime adapter layer}. The resource model defines the platform-level agent representation. The runtime adapter consumes this representation to execute the agent on heterogeneous backends and translates backend-specific behavior back into the platform representation.

\subsubsection{Standardized agent resource model}
The standardized agent resource model in \agentbox is organized around four abstractions. A \emph{stable agent identity} persists independently of the model or execution backend currently used by the agent. A \emph{runtime and capability profile} specifies the selected backend, provider, model, reasoning configuration, and capabilities exposed by the runtime. A \emph{combined interaction-context and execution record} preserves the conversational or coding context and the normalized execution events. Finally, an \emph{execution environment boundary} defines the instructions, repository bindings, available skills, and optional filesystem isolation under which the agent operates.
Separating these aspects allows an agent's identity and accumulated context to remain stable while its runtime configuration and execution environment evolve independently. 

\subsubsection{Runtime adapter layer}
The runtime adapter layer isolates backend-specific execution details from the rest of the platform. Each adapter maps platform-level operations and capabilities to the native interface of its backend and normalizes execution events into a common representation. Platform services can therefore invoke and observe heterogeneous backends through the same interaction model and select backend-dependent behavior based on declared capabilities rather than backend-specific logic. Consequently, agent-owning groups retain control over their preferred models and execution tools, while support for a new backend remains largely confined to its adapter and capability description.

\subsection{Agent Hub}
\label{sec:agent-hub}
Agent capabilities are difficult to reuse across ownership boundaries because they are often intertwined with owner-specific configurations, credentials, execution environments, and accumulated interaction history. Copying prompts or conversation transcripts captures only a partial and quickly outdated snapshot of an agent’s capability, whereas transferring its runtime state risks exposing private data, credentials, and provider-specific resources. Building on the standardized agent representation described above, the Agent Hub separates distributable agent artifacts from provider-controlled runtime resources to support reuse across ownership boundaries.

\agentbox supports capability distribution through two mechanisms: \emph{agent bundles} and \emph{mirror sharing}, with \emph{shadow agents} serving as the consumer-side representation of mirrored agents. 
An \textit{agent bundle} is an installable artifact that packages an agent’s capability description, configuration, exportable resources, and \textit{Agent Card}, while excluding credentials, secrets, private memories, and non-distributable provider resources by default. The Agent Card describes the agent’s capabilities and invocation interface, supporting discovery and delegation. Consumer groups can install a bundle and run the agent within their \agentbox instances using a model of their choice.

When a provider needs to retain control over its model, credentials, private data, or execution environment, \agentbox supports provider-hosted reuse through mirror sharing. Execution and sensitive resources remain within the provider environment, while a consumer-side shadow agent exposes the remote capability through the same standardized interface used for locally installed agents. This design enables reuse without transferring provider-controlled runtime resources.

\subsection{Agent-to-Agent (A2A) Infrastructure}
\label{sec:a2a-protocol}
Agent standardization and capability distribution make heterogeneous agents accessible across ownership boundaries, but effective collaboration additionally requires a uniform communication mechanism. \agentbox builds on the A2A protocol~\cite{google2025a2a}, originally developed by Google, which defines interoperable agent discovery, stateful task exchange, and asynchronous communication across independently implemented agents. \agentbox implements these protocol abstractions and extends their use for organizational-scale collaboration by unifying local and remote invocation, bounding recursive delegation, and propagating execution traces across tasks.

\paragraph{Discovery and uniform invocation}
Agents expose an \textit{Agent Card} (as described in Section~\ref{sec:agent-hub}) for discovery. Once a target is selected, a resolver determines how the request should be delivered. Local agents are invoked through an in-process transport, whereas remote and mirrored agents are reached through an HTTP transport. Both paths are abstracted behind the same A2A invocation interface. This allows callers to delegate work without depending on the target agent’s transport or backend.

\paragraph{Stateful delegation}
A delegated unit of work is modeled as a persistent task that progresses through \textit{submitted} and \textit{working} before reaching \textit{completed}, \textit{failed}, \textit{canceled}, or \textit{rejected}. A task may also enter \textit{input\_required}, suspending execution until additional input is provided by the caller or a human participant. These states describe the execution lifecycle of an individual delegated A2A task; they are distinct from the scheduler claim states used by the Orchestration Layer. After a connection loss, callers reattach to the existing task through \texttt{GetTask} or resubscription if the remote execution continues.

\paragraph{Bounded and observable delegation}
Nested delegations form a delegation graph. Its growth is constrained by server-enforced limits on delegation depth, the number of concurrent delegates, and the total number of tasks associated with a top-level request. By default, \agentbox limits delegation depth to three levels, allows up to five concurrent delegates, and caps the total number of tasks at twenty per request. To detect circular dependencies, each delegation propagates its call chain across agents and \agentbox instances. Any delegation that exceeds these limits or introduces a cycle is rejected with an explicit reason. These controls bound the expansion of recursive delegation and prevent unbounded growth in resource consumption and dependency complexity.

Each delegation propagates trace identifiers and emits typed progress and tool-execution events. Events from delegated tasks are correlated with the parent task and backfilled to the parent task, allowing operators to reconstruct the delegation graph and diagnose failures across local and remote transports. Stateful delegation requires explicit bounds and trace propagation so that nested tasks remain constrained and their execution can be inspected across agent boundaries.

\subsection{Orchestration Layer}
\agentbox provides the \emph{Orchestration Layer} to transform natural-language requirements into executable and recoverable delivery workflows. A requirement enters the Orchestration Layer as an \emph{Issue} associated with its context and project workspace. When decomposition is needed, an issue can be divided into multiple child issues (up to six), which are reviewed and confirmed by a human before execution.

A scheduler polls ready issues and dispatches them to coding threads or, when execution requires another agent, delegates them through A2A. The scheduler enforces concurrency limits and coordinates issue ownership through a five-state claim state machine: \textit{Unclaimed}, \textit{Claimed}, \textit{Running}, \textit{RetryQueued}, and \textit{Released}. These claim states describe scheduler ownership and dispatch eligibility rather than the outcome of the underlying work. Issue execution outcomes are recorded separately: successful completion releases dependent work, retryable failures return the claim to \textit{RetryQueued} with exponential backoff, terminal failures or cancellations close the issue, and \textit{input\_required} pauses execution until additional human input is provided. When issues have dependencies, the scheduler executes them in the required order and passes outputs from completed work to dependent issues.

When all child issues reach terminal execution outcomes, such as completion, terminal failure, or cancellation, the Orchestration Layer associates their available outputs with the parent issue. For coding work, it creates an integration thread to consolidate the child results; otherwise, it synthesizes them into a summary. A runtime broker supervises long-running agent and coding executions across process restarts.

\section{Production Instantiation: Product Delivery}
\label{sec:production-instantiation}
Section \ref{sec:agentbox} presents the mechanisms that enable \agentbox to support agent collaboration. When instantiated in production, these mechanisms are composed into multi-stage delivery workflows that span various engineering roles while preserving existing team structures.

\subsection{Production Setting and Delivery Workflow}
\label{sec:production-setting}
At TikTok, the organizational hierarchy spans multiple nested tiers, from the top level L1 down to L3. Engineering roles including PM, RD, and QA define the functional responsibilities throughout the delivery process. We describe this instantiation in two L2 organizations, anonymized as X1 and X2, each comprising over 200 people. As \autoref{fig:agentbox-workflow} illustrates, \agentbox supports their end-to-end delivery of live requirements across technical design, development, testing, and release, with several having already reached full-stack delivery and gray launch.   

Within this workflow, agents automate development and testing; human engineers retain authority over reviews and high-risk actions, such as design and release. Thus, \agentbox orchestrates stateful execution and cross-role handoffs, maintaining established ownership boundaries.

Leveraging the stateful orchestration and A2A mechanisms detailed in Section \ref{sec:agentbox}, the workflow maintains continuous execution context across heterogeneous agents and roles, allowing interrupted tasks to be \textit{paused}, \textit{retried}, \textit{resumed}, or \textit{escalated} without losing state. Throughout the workflow, artifacts remain subject to strict testing, and failed checks automatically return work to the responsible stage.

\begin{figure}[hbpt]
    \centering
    \begingroup
    \setlength{\unitlength}{0.009\linewidth}
    \begin{picture}(100,72.82)
        \put(0,0){\includegraphics[width=100\unitlength]{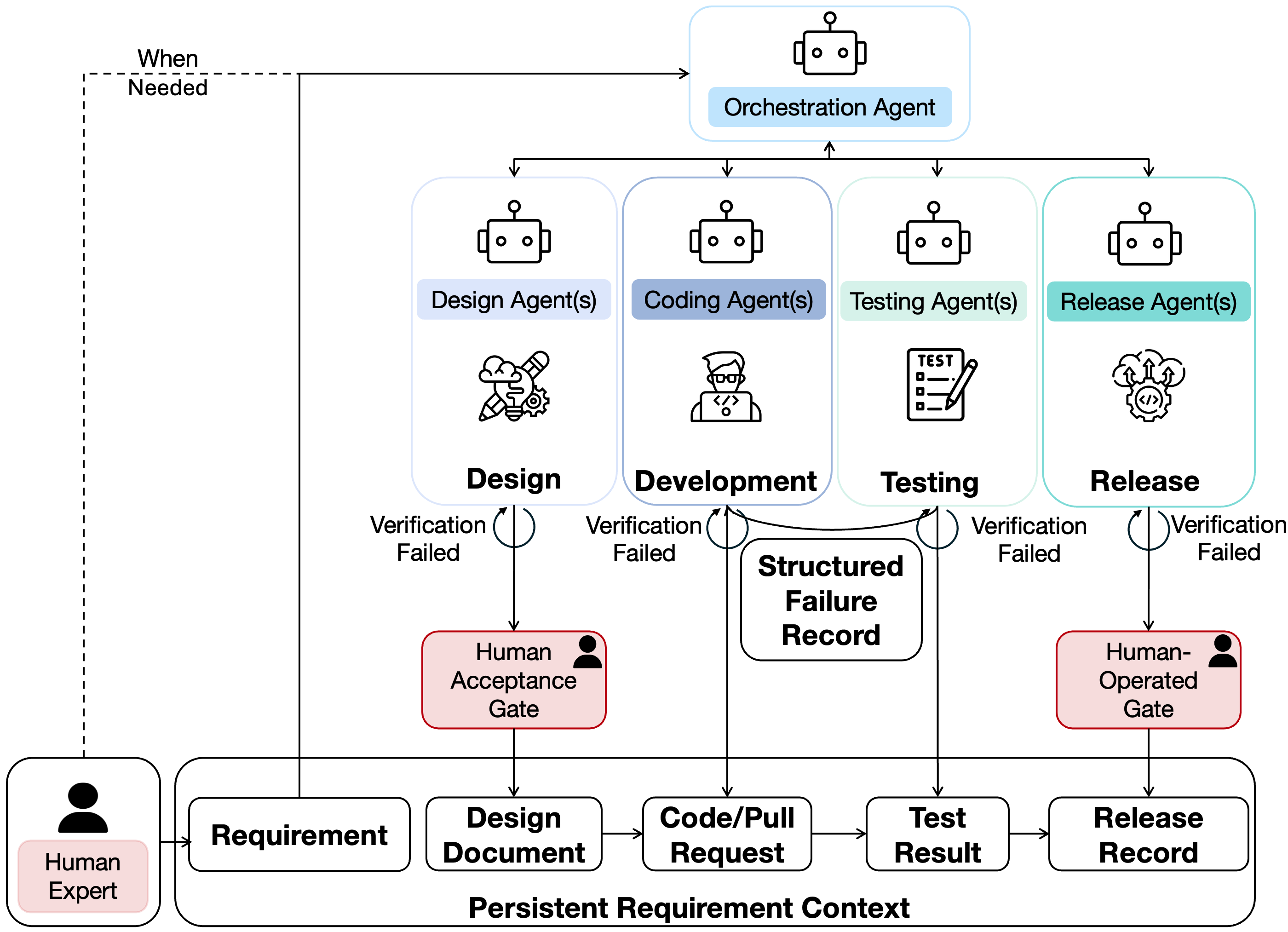}}
    \end{picture}
    \endgroup
    \caption{Production Instantiation of \agentbox}
    \label{fig:agentbox-workflow}
\end{figure}

\subsection{Quality-Controlled Multi-Agent Execution}
\label{sec:quality-multi-agent}
Since downstream activities consume upstream artifacts, errors can easily cascade through the delivery workflow. To mitigate this, the workflow enforces strict responsibility boundaries by assigning specific tasks to specialist agents. For example, a development agent is restricted to code changes. Issues requiring specification updates are routed back to the design stage. To further reduce bias from relying on one model, development and review tasks may be assigned to different model families.

Within these boundaries, execution follows a discipline where tests are defined first. Agents translate predefined acceptance criteria into executable checks, often overlapping test generation with earlier implementation segments to reduce latency. When tests fail, the evaluating agent produces a structured failure record detailing the observed symptom, expected and actual behavior, reproduction steps, and suspected causes. Subsequent repair attempts consume this record directly, providing explicit evidence for the next iteration.

Finally, stage progression is governed by quality gates and programmatic checks. At each boundary, the workflow verifies output structure and inspects repository diffs to prevent unauthorized changes. Violations trigger explicit workflow rollbacks, including routing work from testing back to development, review back to development, review back to design, or design back to requirements. In this context, a workflow rollback denotes returning work to an earlier stage for revision. These controls ensure that execution progresses to the next stage only after the required checks pass.
\section{Production Deployment Study}
\label{sec:evaluation}

Section~\ref{sec:production-instantiation} describes how \agentbox supports a multi-stage product-delivery workflow. To characterize its deployment in production at TikTok, we examine three aspects:
\begin{itemize}
    \item \noindent\textbf{RQ1.} \emph{To what extent is \agentbox adopted in production, and what is the prevalence of package distribution and delegated execution across users?}
    \item \noindent\textbf{RQ2.} \emph{How do live requirements progress through the \agentbox-enabled delivery workflow, and under what circumstances do engineers intervene?}
    \item \noindent\textbf{RQ3.} \emph{What delivery-outcome trends are observed during \agentbox deployment?}
\end{itemize}

\subsection{Study Context}
\label{sec:evaluation-setup}

Development of \agentbox began in March 2026 as part of a broader corporate AI initiative. The core platform features examined in our quantitative analyses stabilized prior to the observation period beginning on June 1, 2026. Adoption remained decentralized and voluntary, with practitioners independently deciding whether and how to integrate the platform. Beyond utilizing preconfigured agents, developers can customize, publish, or import agents through the Agent Hub. A dedicated team of over ten developers maintained the system throughout the study. Consequently, our observations characterize mature voluntary production use rather than initial deployment behavior.

To prevent disruption to ongoing engineering work, we relied on telemetry generated through routine production use. We also maximized the coverage of available evidence using operational workflow records and existing engineering dashboards, avoiding any additional instrumentation or changes to daily development activities.

In accordance with corporate data policies, we report only anonymized aggregate statistics. We exclude sensitive information and employee identifiers from the study, and all findings underwent an internal publication review prior to disclosure.

\subsection{RQ1: Adoption, Distribution, and Delegation}
\label{sec:rq1}

\subsubsection{Data Sources}

We analyzed three internal datasets covering 12 weeks of activity from June 1 to August 23, 2026. The weekly user dataset and the weekly agent dataset encompass user information, agent instances, organizational affiliations, agent categories, and platform interactions. The event dataset contains event-level telemetry to measure overall activity volume and identity completeness, along with A2A communication records for delegation analysis.

\subsubsection{Measures}

We measured platform adoption via weekly active users (WAU), defined as unique authenticated users generating at least one qualifying telemetry event during a Monday through Sunday period. Unique corporate accounts served as stable identifiers for user tracking. We did not extract functional roles for these accounts, as individuals frequently perform tasks across different roles (e.g., developers handling product management duties).

We measured agent usage through weekly active agent instances, identified by owner, installation, and agent identity, along with organizational coverage and agent categories. We report longitudinal activity as agent-instance-weeks, where one active instance in a given week constitutes one observation.

Cross-user distribution was evaluated via Agent Hub download records, specifically tracking downloads where the uploader and downloader account identifiers differed. While this captures capability distribution, it does not intrinsically confirm productive use. Finally, A2A activity was measured by tracking agent executions initiated by other agents, categorized by the invoked agent's type.

\subsubsection{Results and Analysis}

\begin{figure}
    \centering
    \includegraphics[width=0.95\linewidth]{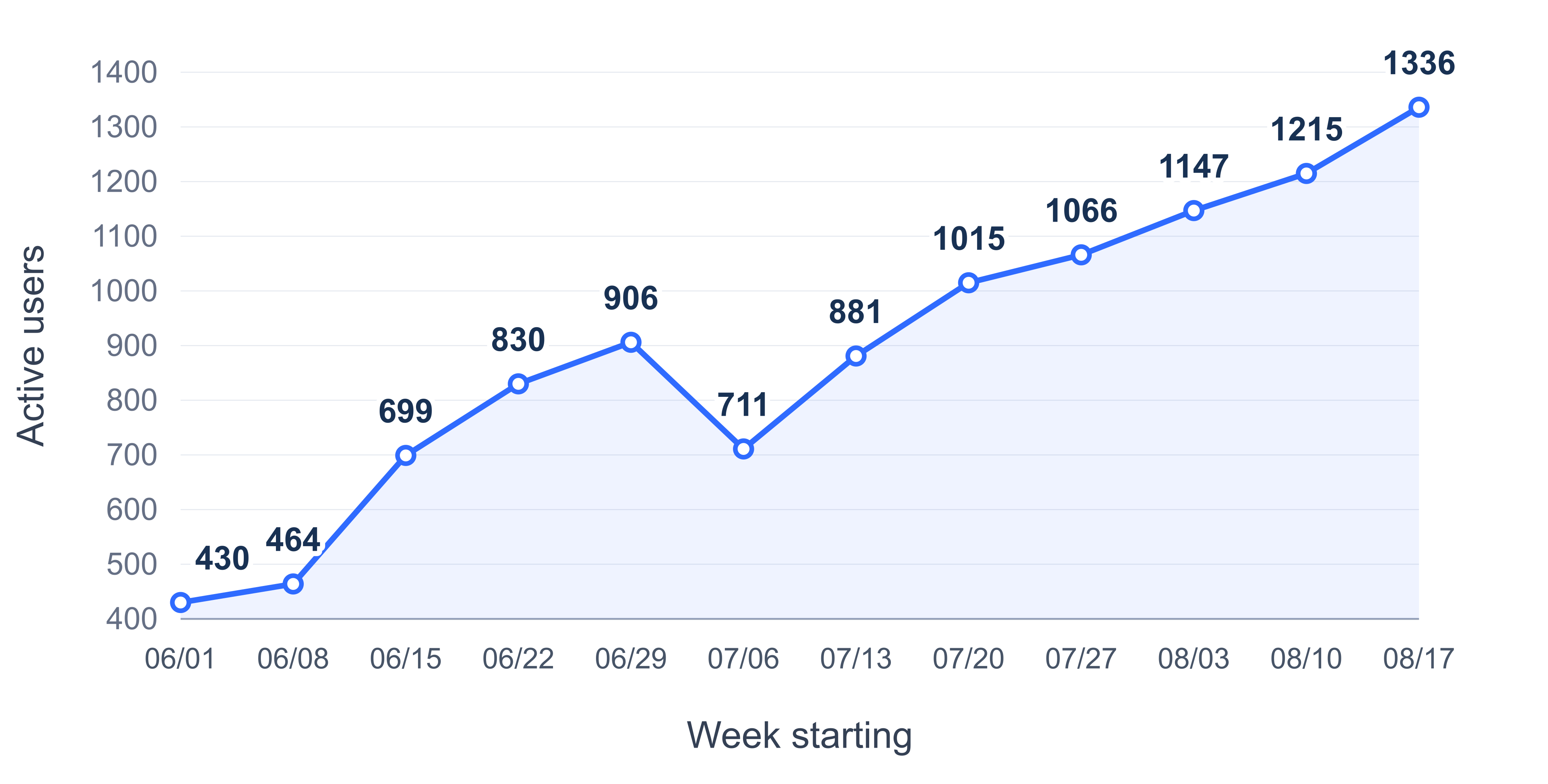}
    \caption{Weekly Active Users (WAU) Measured by Unique Authenticated Accounts}
    \label{fig:weekly-active-user}
\end{figure}

\begin{figure}
    \centering
    \includegraphics[width=0.95\linewidth]{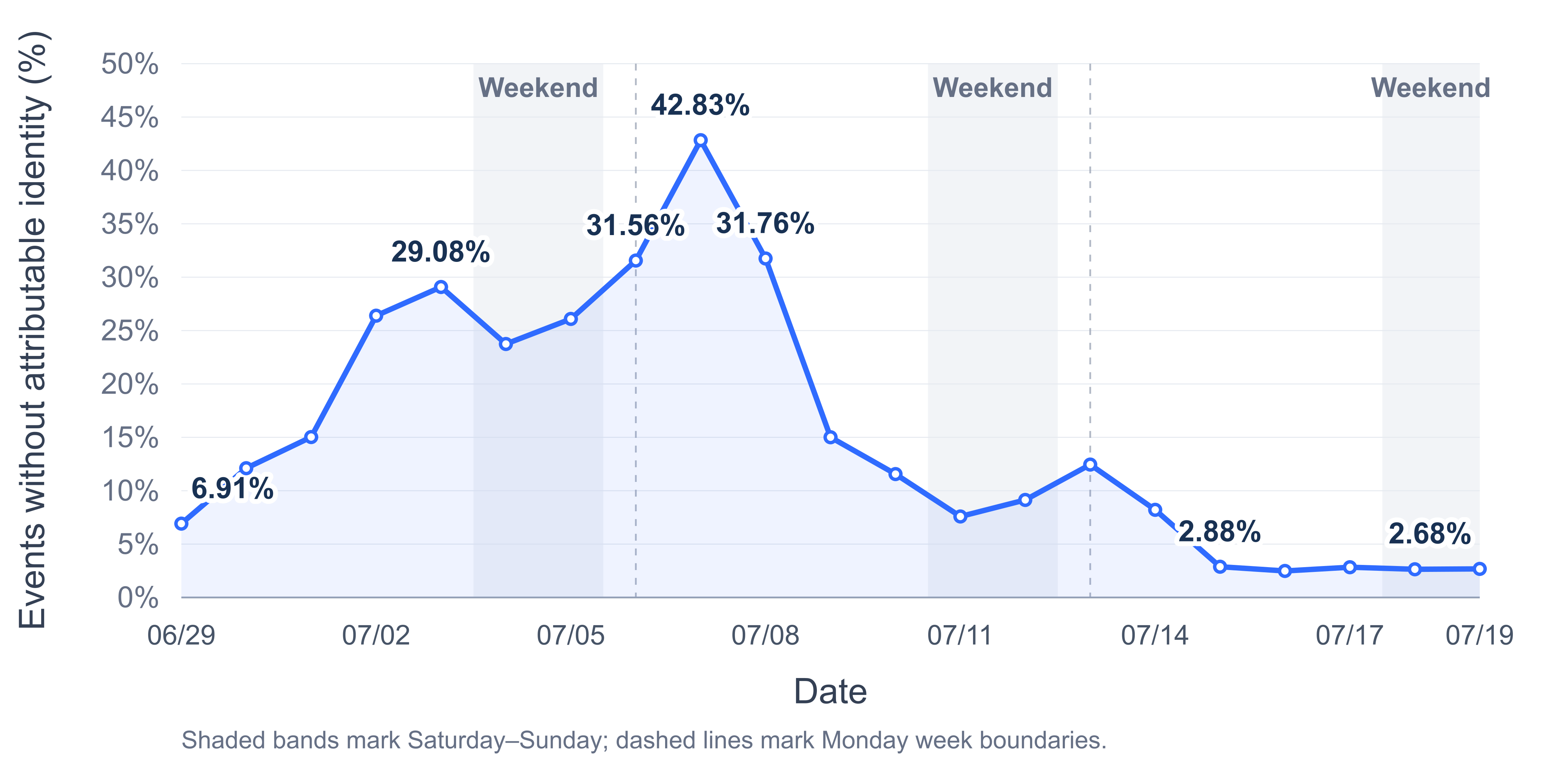}
    \caption{Daily Percentage of Telemetry Events Without Attributable Identity}
    \label{fig:event}
\end{figure}

The WAU data in \autoref{fig:weekly-active-user} demonstrate significant overall growth throughout the observation period. While the metric ultimately increased by 210.70\%, growing from 430 in the week of June 1 to 1,336 by August 17, this upward trajectory experienced a brief interruption. After a steady initial rise to 906 users by the week of June 29, the WAU temporarily declined to 711 during the week of July 6.

This apparent 21.52\% drop was likely an artifact of identity-related telemetry undercounting rather than a genuine decrease in user engagement. During this exact timeframe, the total telemetry volume actually increased by 31.93\%, surging from 60,828,234 to 80,251,163 events. The event dataset in \autoref{fig:event} further corroborates this reporting issue by revealing that the daily share of unattributed events spiked to between 31.56\% and 42.83\% from July 6 to July 8. This share subsequently stabilized at 2.49\% to 2.88\% after July 15. Although the precise impact of the undercounting remains undetermined, as the telemetry cannot separate missing identities from legitimately unauthenticated usage, the data anomaly was short-lived. WAU subsequently rebounded for six consecutive weeks, reaching a study peak of 1,336. 

\begin{findingBox}
During the observation period from June 1 to August 23, 2026, the number of unique weekly active users of \agentbox grew by 210.70\%, increasing from 430 to a peak of 1,336 in the final week. This sustained growth under decentralized and voluntary adoption indicates widespread platform uptake across the company.
\end{findingBox}

The agent dataset contained 17,709 active agent-instance-weeks distributed across 24 L1, 79 L2, and 170 L3 organizational units. This activity spanned three primary agent categories. Built-in agents distributed with \agentbox accounted for 8,649 observations, representing 48.84\% of the total. Locally configured agents accounted for 7,744 (43.73\%) observations, and agents imported from the Agent Hub contributed 1,316 (7.43\%) observations.

To examine whether Hub packages were distributed beyond their original uploaders, we analyzed Agent Hub download records. The Hub recorded 2,031 downloads involving 101 agents. Among the 382 downloads with identifiable uploader and downloader identities, 245 (64.14\%) were performed by users other than the original uploader. This cross-user distribution involved 117 distinct uploader and downloader pairs. The remaining 1,649 anonymous downloads could not be classified.

\begin{findingBox}
Agent activity extended beyond built-in agents to locally configured and Hub-imported agents. Furthermore, 64.14\% of identifiable Hub downloads involved users other than the original uploader, providing evidence that packaged agent capabilities are actively shared and distributed.
\end{findingBox}

To understand platform delegation, we examined agent-to-agent communication. The event dataset contained 41,394 A2A chat-run records involving 477 caller identifiers and 852 target-agent names. 
Locally configured agents received the majority of invocations at 25,958 (62.71\%), followed by built-in agents at 10,195 (24.63\%) and Hub-imported agents at 5,241 (12.66\%). 

\begin{findingBox}
Production A2A use was dominated by locally configured agents, which received 62.71\% of all 41,394 invocations, a share more than two times that of built-in agents (24.63\%). Hub-imported agents also participated as execution targets, contributing 12.66\%, highlighting a diverse ecosystem of delegated execution.
\end{findingBox}

\subsection{RQ2: Workflow Execution and Human Intervention}
\label{sec:rq2}

\subsubsection{Data Sources}
We analyzed 21 production requirements (seven from X1, 14 from X2) from the engineering organizations introduced in Section~\ref{sec:production-instantiation}. We selected requirements from X1 and X2 because they maintained relatively mature \agentbox-enabled delivery workflows and traceable execution records. We extracted documentation on workflow progress, execution stages, human interventions, validation activities, failures, recovery actions, and outcomes. Because these records were operational, their structural detail varied across requirements.

\subsubsection{Measures}
We defined a \textit{human intervention} as a documented human action that altered workflow execution, such as unblocking, correcting, redirecting, approving, or manually retrying work. Routine planned reviews without execution-changing actions were excluded. We characterized human involvement along three dimensions. First, we recorded \textit{occurrence}, noting whether execution involved at least one intervention; this status was available for all 21 requirements. Second, for intervention records with sufficient contextual information, we documented the \textit{context}, including the delivery stage of the intervention (e.g., design, development, testing) and its immediate circumstances (e.g., clarifications, execution failures, or resource constraints). Third, where available, we recorded the subsequent workflow \textit{outcome} (e.g., continuation, waiting, termination), treating missing outcomes as unknown. Across the 21 requirements, 191 human interventions were recorded, of which 15 had detailed records supporting stage and outcome classification. The organizations performing the interventions documented and analyzed them, then shared the records with the \agentbox maintenance team to discuss intervention triggers and how to address the underlying issues.

\subsubsection{Results and Analysis}
To support the cross-stage dependencies described in Section~\ref{sec:production-setting}, the workflow retained artifacts and decisions at the requirement level. This persistence ensured that stage outputs remained available to subsequent agents, even after human revisions or execution interruptions.

One example requirement provided by the \agentbox maintenance team illustrates how these persisted artifacts supported coordination across agents and delivery stages. The workflow began with an analysis agent producing a human-reviewed acceptance baseline comprising six versioned user journeys~\cite{figmaUserJourney} and 26 numbered assertions. Once this baseline was finalized, it became the shared reference for subsequent activities. The orchestration agent then began dispatching six development segments. In parallel, a test-writing agent translated the already-defined acceptance criteria into executable checks, allowing test generation and implementation to overlap while preserving the test-first baseline. As development progressed, test agents evaluated the resulting changes against this baseline and recorded failures for coding agents to address. An independent test agent then reran the affected checks against the unchanged acceptance criteria. In this way, the acceptance specification evolved from an analysis artifact into a persistent workflow input shared across orchestration, development, and verification.
This same requirement also shows how persisted state supported continuation when execution was interrupted. During development, an upstream interface mismatch blocked further progress, requiring the workflow to pause for an engineer’s decision. After the change was approved and incorporated into a new baseline version, the orchestration agent resumed dispatching the remaining development segments. A second interruption occurred during verification, when an environment dependency prevented a read-back test from proceeding. The test agent requested the missing resource and, once it became available, continued from the existing verification state. It identified two code defects, routed them back for correction, and triggered an independent rerun of the affected checks. The workflow ultimately verified all 26 assertions and produced a pull request.

Beyond this illustrative case, human intervention occurred in 8 of the 21 requirements. Across these, we identified 15 specific interventions with determinable delivery stages out of 191 records: 11 in development, two in technical design, one in test preparation, and one in testing. We identified human handoffs in 5 of the 21 requirements via @Bot messages, clarification requests, and requests for input following blocked execution, as the records lacked a structured \texttt{input\_required} field. Because the records lack a systematic way to track sensitive confirmation actions, we report the observed PR hook gating event simply as an example and make no attempt to establish an exact frequency.

Furthermore, permission and resource constraints affected 5 of the 21 requirements, spanning access boundaries for Figma~\cite{figmaFigmaCollaborative}, codebases, internal tools, and testing environments or resources. Two of the 21 requirements (9.52\%) involved device-based testing, manual preparation of test data, or human judgment of test outcomes. X2's automated-validation records contained 19 failures, none of which was classified as a valid product bug; the documented failures instead involved execution environments, deployment, missing testing resources, or permissions. Thus, automated execution failures primarily originated from operational constraints, including missing resources, dependencies, and permissions, rather than code generation errors. Consequently, human interventions were triggered to resolve these specific environmental blocks, allowing executions to continue.

As of August 23, 2026, out of X2's 14 requirements, four were delivered, three were at the acceptance stage, and six were awaiting clarification or compliance review. Status information was unavailable for the remaining one X2 requirement and all seven X1 requirements.

\begin{findingBox}
The majority of labeled interventions (11 of 15) occurred during development. X2’s automated-validation records contained 19 failures involving operational constraints such as resource access, execution dependencies, and validation conditions. Taken together, these records highlight operational constraints as sources of friction in \agentbox-assisted development.
\end{findingBox}

Human intervention rarely terminated execution. In 12 of the 15 interventions, execution continued or was recovered after engineers provided missing inputs, corrected artifacts, or resolved blockers. After the remaining 3 out of 15 interventions, execution entered a waiting or holding state pending clarification, approval, compliance review, or testing resources; none of these 15 recorded post-intervention outcomes was classified as termination. These cases indicate that human intervention served as an intermediate control point, allowing execution to pause and resume from the existing state.

\begin{findingBox}
Human intervention most often served as a recovery or control mechanism rather than a terminating action, as execution continued after 12 of the 15 instances and entered a holding state for the remaining three.
\end{findingBox}

\subsection{RQ3: Delivery-Outcome Trends and Attribution Limits}
\subsubsection{Dashboard Delivery Trends}
We analyzed organizational outcomes using monthly dashboard data (January--August 2026) from the L1 parent organization and its two L2 subunits, X1 and X2, which established complete \agentbox workflows as early adopters. We analyze \textit{delivery time} (i.e., calendar days from requirement acceptance to testing completion) and \textit{per-engineer throughput} (i.e., monthly requirements delivered per engineer). While January provides a pre-\agentbox baseline for L1, metric tracking for X1 and X2 only began in June following a reorganization in May. Therefore, we evaluate both metrics across all three units over a common June--August period.

\begin{table}[hbpt]
\caption{Delivery Time and Throughput Changes}
\label{tab:rq3-data}
\centering
\footnotesize
\begingroup
\setlength{\tabcolsep}{3pt}
\renewcommand{\arraystretch}{1.18}
\begin{tabular*}{\columnwidth}{@{\extracolsep{\fill}}llcrrr@{}}
\toprule
\textbf{Measure} & \textbf{Period} & \textbf{Org.} &
\textbf{Start} & \textbf{End} & \textbf{Change} \\
\midrule
\multirow{4}{*}{\shortstack[l]{Delivery \\ Time\\(calendar days)}}
& Jan.--Aug.
     & L1 & 23.30 & 13.80 & $-40.77\%$ \\
\cmidrule(l){2-6}
& \multirow{3}{*}{June--Aug.}
     & L1 & 19.83 & 13.80 & $-30.41\%$ \\
&    & X1 & 14.15 & 14.07 & $-0.57\%$  \\
&    & X2 & 16.92 & 9.44  & $-44.21\%$ \\
\midrule
\multirow{4}{*}{\shortstack[l]{Monthly\\Throughput\\(req./eng.)}}
& Jan.--Aug.
     & L1 & 1.31 & 1.90 & $+45.04\%$ \\
\cmidrule(l){2-6}
& \multirow{3}{*}{June--Aug.}
     & L1 & 1.66 & 1.90 & $+14.46\%$ \\
&    & X1 & 1.26 & 1.74 & $+38.10\%$ \\
&    & X2 & 1.11 & 2.01 & $+81.08\%$ \\
\bottomrule
\end{tabular*}
\endgroup
\end{table}

As detailed in Table~\ref{tab:rq3-data}, L1 recorded a 40.77\% reduction in delivery time from January to August. Over the common June--August period, both metrics improved across all three units: delivery time decreased (most notably by 44.21\% in X2) and throughput concurrently increased, with X1 and X2 demonstrating the largest relative gains. While these positive temporal trends coincide with the adoption of \agentbox, aggregate dashboards cannot isolate the tool's precise contribution from other contemporaneous organizational changes. Thus, these aggregate trends require complementary case-specific evidence to contextualize the tool's actual impact.

\begin{findingBox}
During the common June--August period, delivery time decreased and per-engineer throughput increased across all three organizational units. Notably, X2 exhibited the largest relative reduction in delivery time, while both X1 and X2 demonstrated substantially larger throughput gains than the L1 aggregate. 
These results show that substantial throughput gains can coexist with limited reductions in end-to-end delivery time.
\end{findingBox}

\subsubsection{Requirement-Level Development Effort}
We analyzed the only four requirements (C1–C4) from the RQ2 dataset with accompanying time records. As Table II details, the case records report the total agent-assisted effort and available stage-time records, alongside traditional-workflow estimates made before work began by the responsible engineers, based on experience and assuming no AI assistance. All effort-based metrics are reported in person-hours, having been converted from their original person-day units based on an 8-hour workday. Importantly, stage time records exclude deployment. Because these records capture overlapping elapsed time involving handoffs, communication, rework, and multiple people working in parallel, they are not an additive breakdown of total effort.

\begin{table}[hbpt]
\caption{Development Effort and Stage Durations for the Anonymized Requirement-level Cases}
\label{tab:rq3-cases}
\centering
\scriptsize
\begingroup
\setlength{\tabcolsep}{2.5pt}
\renewcommand{\arraystretch}{1.3}
\begin{tabular}{c|c|c|c|c|c|c}
\toprule
\hline
\rule{0pt}{3ex}
\multirow{2}{*}{\textbf{Case}} &
\multirow{2}{*}{\shortstack{\textbf{Agent-assisted}\\\textbf{effort}\\\textbf{(person-hours)}}} &
\multirow{2}{*}{\shortstack{\textbf{Traditional}\\\textbf{estimate}\\\textbf{(person-hours)}}} &
\multirow{2}{*}{\shortstack{\textbf{Relative}\\\textbf{effort}\\\textbf{change}}} &
\multicolumn{3}{c}{\textbf{Stage-time record (hours)}} \\
\cline{5-7} 
& & & & 
\textbf{Design} &
\textbf{Development} &
\textbf{Testing} \\[1.5ex]
\hline
C1 & 24.00 & 8.00 & $+200.00\%$  & 0.63 & 1.20 & 22.58 \\
\hline
C2 & 2.72 & 8.00 & $-66.00\%$  & 0.80 & 0.24 & 1.73  \\
\hline
C3 & 24.00 & 28.00 & $-14.29\%$ & 0.74 & 21.60 & 2.32 \\
\hline
C4 & 6.40 & 8.00 & $-20.00\%$ & 0.51 & 1.20 & 3.12 \\
\hline
\bottomrule
\end{tabular}

\vspace{2pt}
\parbox{0.5\textwidth}{\scriptsize
Relative effort change is calculated as $(E_{\mathrm{agent}}-E_{\mathrm{trad}})/E_{\mathrm{trad}}\times100\%$. Positive values indicate higher agent-assisted effort, whereas negative values indicate lower effort.}
\endgroup
\end{table}

As Table~\ref{tab:rq3-cases} shows, agent-assisted effort was lower than traditional estimates in three of the four cases. The sole exception, C1 (i.e., a payment-related requirement), required 24.00 person-hours against a traditional estimate of 8.00 person-hours, while its testing stage spanned 22.58 hours. Consequently, aggregate effort across all four cases increased by 9.85\% (57.12 vs.\ 52.00 person-hours), an outcome entirely driven by C1's testing overhead. Thus, individual effort reductions in most cases did not yield an overall aggregate saving. This case suggests that while \agentbox facilitates implementation, testing still requires substantial time.

\begin{findingBox}
Agent-assisted effort was lower than traditional estimates in three of four cases, demonstrating relative reductions ranging from 14.29\% to 66.00\%. 
However, C1 demonstrates that while \agentbox accelerates implementation, the engineering burden shifts to validation and testing, as verifying the correctness of this risk-sensitive functionality required substantial manual effort.
\end{findingBox}

\section{Discussion}
\label{sec:discussion}

\subsection{Implications}
This section discusses the implications of our findings. Given that our empirical evidence is derived from a single industrial context over a limited observation period, we frame these insights as deployment-specific lessons.

Adoption of \agentbox grew under voluntary use (Finding~1), and much of the resulting activity involved independently developed and user-configured agents. Hub packages were downloaded by users beyond their original creators (Finding~2), and locally configured agents received most A2A invocations (Finding~3). This reliance on diverse, customized agents reflects the inherent heterogeneity of cross-functional software delivery, where distinct engineering roles operate under disparate technical and operational constraints. Aligning with Conway’s Law~\cite{conway1968committees}, our findings suggest that agentic automation scales most effectively when its architecture mirrors, rather than disrupts, these established organizational boundaries. Given this organizational reality, such activity would have been difficult to support had participation required a common model, runtime, or toolchain. Platforms such as \agentbox should therefore standardize the interoperability contract for agent discovery, distribution, and delegation, while leaving models, tools, and execution environments under agent-owner control. This decoupling lets capabilities be distributed and delegated across independently developed agents without requiring a uniform implementation stack.

However, interoperability alone does not guarantee continuity across delivery stages. As demonstrated in the requirement traced in RQ2, maintaining a shared acceptance baseline was essential for guiding parallel test generation, implementation, and subsequent re-verification. Because the system maintained persistent state, execution could smoothly resume after two separate interruptions rather than requiring a complete restart. Without this persistence, every cross-agent handoff or execution pause would force the costly reconstruction of context and artifacts. Therefore, intermediate artifacts should not be viewed as transient agent outputs; instead, they should serve as workflow inputs persisted within a requirement-scoped state.

Beyond cross-stage continuity, this persisted state in \agentbox also enables the workflow to incorporate human intervention without abandoning the ongoing execution. Our observations indicate that human interventions included responses to external operational constraints, such as missing permissions or unprovisioned environments. Notably, none of the 19 automated-validation failures in X2 were classified as valid product bugs (Finding~4). Because these blockers represent external dependencies rather than irrecoverable crashes, the persisted state allows the workflow to safely pause until a human resolves the issue. In the recorded outcomes, execution successfully resumed or recovered following 12 of the 15 documented interventions, with zero cases resulting in workflow termination (Finding~5). These findings suggest that human intervention should be modeled as a standard workflow transition rather than an exceptional system failure. Preserving execution state across these pauses allows engineers to safely perform manual corrections or authorizations. Consequently, human experts retain explicit control over high-risk actions while preserving the workflow for subsequent resumption.

At the organizational level, the deployment of \agentbox coincided with reductions in delivery time and increases in per-engineer throughput (Finding~6). While these aggregate metrics indicate accelerated delivery, they do not capture stage-level engineering effort. Agent-assisted effort was lower than estimates in three of the four cases; however, C1 illustrates that while implementation is automated, testing can still take substantial time. For this risk-sensitive requirement, the testing stage spanned 22.58 hours (Finding~7). Although four cases cannot support general conclusions, C1 shows that agent-assisted implementation can coexist with a lengthy testing stage for risk-sensitive changes. Delivery evaluation requires combining stage-level effort with operational costs and broader productivity measures \cite{forsgren2021space,kapoor2025ai}.

\subsection{Threats to Validity}
\label{sec:evaluation-threats}

Our measures serve as proxies for interoperability and delivery behavior rather than direct evidence of output quality. For instance, an observed A2A invocation establishes protocol usage but not output utility, and a cross-user Hub download demonstrates distribution rather than subsequent execution. Similarly, because A2A telemetry logs contain transient recorded identifiers rather than stable unique-agent identities, they do not support the reconstruction of definitive delegation graphs or cross-role interactions. We mitigate these threats by defining each measure explicitly, restricting our A2A analysis to aggregate invocations, and avoiding extrapolation from the 382 identifiable downloads.

The live deployment lacked a controlled environment, and \agentbox adoption was voluntary among early-adopting groups with mature workflows (X1 and X2). Consequently, the observed outcomes may reflect concurrent organizational changes or tooling improvements rather than solely \agentbox. Furthermore, aggregate dashboard exports lack explicit links to specific requirements. Additionally, the four effort analysis cases evaluate performance against preliminary engineering estimates rather than observed effort from an unassisted control group. We address these threats by disclosing our selection criteria, reporting unadjusted descriptive changes without inferential statistical analysis, and reporting all four selected cases. We therefore interpret these findings as temporal associations rather than causal effects, noting that stronger attribution would require pre-deployment, requirement-level instrumentation in future studies.

Our results are based on a limited observation period within a single company. Because agentic workflows were not deployed uniformly, results may differ in less mature settings; thus, we restrict our claims to early evidence of production feasibility. Finally, while corporate confidentiality prevents the release of raw telemetry, we detail our metric definitions and aggregation methods to ensure strict methodological transparency.

\section{Related Work}
\label{sec:related-work}
\subsection{Agentic Software Engineering and Multi-Agent Systems}
Existing literature extensively surveys agent applications throughout the software lifecycle~\cite{liu2025large,he2025llm}.
AutoGen supports programmable agent conversations integrating tools and human input \cite{wu2024autogen}.
Representative systems integrate coding, testing, and repair with human supervision~\cite{applis2026unified,lyu2026thebotcompanyselforganizing,mirchev2026autocoderover}, while tools like TraceDev and EvoDev manage artifact traceability and feature-specific contexts~\cite{chen2026tracedev,liu2026evodev}. Concurrently, industrial organizations deploy agents for automated test generation, repair~\cite{rastenis2026automated,maddila2026agenticprogramrepair}, incident triage~\cite{yu2025triangleempoweringincident,di2026openderiskanindustrial}, and large-scale maintenance~\cite{mockus2026autonomousrefactoringfor}, with systems like WhatsCode supporting continuous DevOps operations~\cite{mao2026whatscodelargescale}.

\agentbox extends this empirical foundation by orchestrating requirement-driven delivery across the design, implementation, testing, and release stages. To achieve this, it coordinates stage-specific agents through formal artifact handoffs and integrates human engineers directly into the clarification, execution, and review processes.

\subsection{Interoperability and Governed Agent Infrastructure}
Existing standards like MCP and A2A formalize tool access and task communication~\cite{anthropic2024mcp,google2025a2a}, while frameworks including IoA, Open Agent Specification, and AOrchestra support heterogeneous integration and dynamic delegation~\cite{chen2025internetofagents,amini2026openagentspecification,ruan2026aorchestraautomatingsub}. Infrastructure solutions manage registration and execution services~\cite{pautsch2026agenthubaregistry,mei2025aiosllmagent,wang2026theopenhandssoftware}, with systems like Comfey validating cross-team coordination in production~\cite{yao2026anagenticframework}. To ensure reliability, tools such as AgentBound and SAGA enforce runtime governance and access controls~\cite{wang2026agentspeccustomizableruntime,buhler2026agentboundsecuringexecution,batole2026refineact,syros2026sagaasecurity}. Complementing these guardrails, SEMAP structures coordination through behavioral contracts~\cite{mao2025towardsengineeringmulti},
RocketMQ-A2A supports replayable event streams~\cite{zhou2026rocketmqa2areliable}, SagaLLM addresses context management and recovery~\cite{chang2025sagallmcontextmanagement} and Wink addresses behavioral failures~\cite{nanda2026winkrecoveringfrom}. ExoFlow separates execution from recovery~\cite{zhuang2023exoflow}; clinical deployments combine agent lifecycles and human oversight~\cite{lopes2026engineering}.

\agentbox builds directly on these protocols and governance strategies to unify agents developed by distinct engineering groups across heterogeneous execution environments. By connecting local and provider-hosted backends, its resource model and runtime adapters standardize agent invocation. Supported by the Agent Hub and A2A, \agentbox enables cross-boundary capability reuse and delegation, relying on persistent state, bounded execution, recovery pathways, and human oversight to support governed execution and recovery across delivery stages.

\subsection{Empirical Studies of AI-Assisted Software Delivery}
Empirical studies of AI coding assistance report productivity gains in some settings~\cite{paradis2025how,cui2026effects} and slowdowns in others~\cite{becker2025measuring}, with results depending on the tools, developers, and tasks studied.
Broad industrial surveys, repository analyses, and practitioner studies concurrently investigate adoption trends, artifact reuse, and production evaluation practices~\cite{chen2026beyond,robbes2026agenticmuchadoption,zhu2026latentreusein,pan2026characterizingagentsin}. Moreover, recent literature addresses the operational realities of agent deployment by cataloging execution trajectories, systemic challenges, multi-agent failure modes \cite{cemri2026multi}, and software process errors~\cite{wang2026agentsystemoperations,wang2026agenttrajectory,bouzenia2025understandingsoftwareengineering,chen2026beyondfinalcode}.

Building on these studies, we shift the focus from individual coding tasks, agent adoption, and execution trajectories to the cross-stage coordination of heterogeneous agents in production software delivery. We examine how \agentbox supports agent distribution, A2A delegation, multi-stage workflow progression, and human-in-the-loop recovery across the software development lifecycle. Furthermore, we characterize observed changes in development effort, end-to-end delivery time, and requirements throughput per engineer. Unlike controlled productivity experiments, our deployment-based analysis distinguishes initial agent adoption from successful runtime execution, reporting these operational and productivity outcomes descriptively rather than causally.
\section{Conclusion and Future Work}
\label{sec:conclusion}

Deploying \agentbox at \tiktok proved that heterogeneous agents can be standardized and coordinated in production software delivery. This experience also revealed the next major challenge. Moving from basic interoperability to robust production workflows demands deeper infrastructural support, specifically for state preservation, failure recovery, and authorization controls.

Building on these insights, our future work aims to mature \agentbox into a governed ecosystem. We plan to introduce versioned workflow representations. Capturing composition, dependencies, and runtime constraints will facilitate testing, staged rollouts~\cite{googleCanaryDeployment}, and systematic reuse.
As workflows scale, ensuring reliability becomes critical. To formalize governance, we will expand our state recovery and human-in-the-loop mechanisms with risk-adaptive authorization models. Enforcing scoped credentials and mandatory approvals secures sensitive actions and prevents unauthorized access.
Finally, to sustain this evolution, we will establish a systematic feedback loop. Converting production traces, human interventions, and failures into data-driven evaluation suites will iteratively improve agents and workflows. 

\scriptsize
\bibliography{reference}
\bibliographystyle{ieeetr}

\end{document}